%% file: arxiv.tex
\documentclass[11pt,a4paper]{article}
\usepackage[T1]{fontenc}
\usepackage[utf8]{inputenc}
\usepackage{lmodern}
\usepackage[margin=2.5cm]{geometry}
\usepackage{amsmath}
\usepackage{graphicx}
\usepackage{booktabs}
\usepackage[labelsep=period,font=small]{caption}
\usepackage[section]{placeins} %
\usepackage{url}
\usepackage[hidelinks]{hyperref}
\usepackage{apacite} %
\AtBeginDocument{\let\cite\shortcite}
\graphicspath{{figures/}}
\newcommand{\fit}[1]{\resizebox{\ifdim\width>\linewidth\linewidth\else\width\fi}{!}{#1}}
\newcommand{\acknowledgments}{\section*{Acknowledgments}}
\title{TimesFM-Picker: Seismic Phase Picking With a General-Purpose Time-Series Foundation Model}
\author{Yusuf Sezer Car\textsuperscript{1}, Çağrı Diner\textsuperscript{2}\thanks{Corresponding author: \texttt{cagri.diner@bogazici.edu.tr}}, Barathan Aslan\textsuperscript{3},
  Batuhan Kalem\textsuperscript{4}, Erdem Ata\textsuperscript{5}\\[1.5ex]
  \makebox[0pt]{\parbox{1.1\textwidth}{\centering\footnotesize\normalfont
  \textsuperscript{1}Computational Social Sciences, Graduate School of Social Sciences and Humanities, Koç University,
  İstanbul, Turkey\\
  \textsuperscript{2}Department of Geophysics, Kandilli Observatory and Earthquake Research Institute, Boğaziçi University,
  İstanbul, Turkey\\
  \textsuperscript{3}Department of Computer Engineering, Boğaziçi University, İstanbul, Turkey\\
  \textsuperscript{4}Department of Mathematics, Boğaziçi University, İstanbul, Turkey\\
  \textsuperscript{5}UKRI AI Centre for Doctoral Training in AI for Sustainability, University of Southampton,
  Southampton, United~Kingdom}}}
\date{}

\begin{document}
\maketitle

\begin{abstract}
\input{sections/abstract}
\end{abstract}

\input{sections/body}

\input{sections/endmatter}

\bibliography{references}

\clearpage
\setcounter{table}{0}
\setcounter{figure}{0}
\renewcommand{\thetable}{S\arabic{table}}
\renewcommand{\thefigure}{S\arabic{figure}}
\renewcommand{\theHtable}{S\arabic{table}}
\renewcommand{\theHfigure}{S\arabic{figure}}

\begin{center}
{\Large Supporting Information}
\end{center}

\input{sections/si_text}

\FloatBarrier
\input{sections/si_floats}

\end{document}

%% file: sections/abstract.tex
Deep-learning phase pickers are typically trained from scratch on large labeled seismogram archives and often lose accuracy in new regions. We test whether a general-purpose time-series foundation model, pretrained without seismic data, can serve as the basis of a phase picker instead. TimesFM-Picker keeps TimesFM 3.0 frozen and trains only a compact head, with fewer parameters than PhaseNet, to map its internal representations to P- and S-phase probabilities. Evaluated within and across two large benchmark datasets (STEAD and INSTANCE), it achieves higher F1 scores and fewer false alarms than PhaseNet trained on the same traces. The gains are largest for arrivals with a low signal-to-noise ratio and when a picker is applied to the dataset it was not trained on. With a tenth of the training data, TimesFM-Picker approaches or exceeds PhaseNet trained on all of it. Across datasets it also outperforms the pretrained PhaseNet and EQTransformer, which were trained on 16 to 22 times more traces, and it matches or outperforms a fine-tuned seismic foundation model (SeisLM). Inference, however, is more than three orders of magnitude slower than with PhaseNet. General time-series foundation models therefore merit further study in seismology, as backbones in their own right and as a starting point for seismic foundation models.

%% file: sections/body.tex
\section{Introduction}\label{sec:1}

Automatic phase picking, the detection of P and S arrivals and the estimation of their onset times, is the first step of nearly every earthquake monitoring workflow, and its quality propagates into event detection, location and catalog completeness. Over the past decade, deep-learning pickers such as PhaseNet \cite{zhu2019phasenet} and EQTransformer \cite{mousavi2020earthquake} have replaced classical methods in many applications. Trained on hundreds of thousands to millions of analyst-labeled seismograms, they detect more events and time them more accurately than energy- or statistics-based methods. The SeisBench toolbox has made these models and their training data widely available \cite{woollam2022seisbench}.

Such networks are trained from scratch for a single task, and their performance depends on how closely the target data resemble the training data. A systematic comparison on the SeisBench pick benchmark showed that their accuracy drops when they are applied to data from other regions \cite{munchmeyer2022which}. Adapting a picker to a new region, scale or instrument type therefore usually involves fine-tuning on newly labeled data \cite{chai2020using,lapins2021little,bornstein2024pickblue,niksejel2024obstransformer}, more recently also with parameter-efficient methods \cite{abdullin2025parameter}. Local labels may be scarce, however, especially for a network that has only just begun operating.

Foundation models offer a way to reduce this dependence on labels. Seismology has begun to develop its own: SeisLM \cite{liu2024seislm}, SeisT \cite{li2024seist}, SeisCLIP \cite{si2024seisclip}, U-Trans \cite{saad2026utrans} and the Seismic Foundation Model \cite{sheng2025seismic} are all pretrained on large, curated archives of seismic waveforms. A recent comparison of pretraining objectives for such models found that changing the objective mainly shifts skill between downstream tasks \cite{laurenti2026glorified}. In parallel, general-purpose time-series forecasting models such as TimesFM \cite{das2024decoder} have been pretrained on diverse collections of real and synthetic series and can forecast unseen series without further training. These models have been benchmarked on forecasting seismic wavefields \cite{yermakov2026seismic} and earthquake catalogs \cite{jafari2024time}. Foundation models from other domains have also been transferred to seismology: a largely frozen language model has been adapted to seismic tasks \cite{wang2026seismollm}, a speech-recognition model has been fine-tuned to track fault displacement from seismic signals \cite{johnson2025asr}, an audio-compression autoencoder has been fine-tuned on seismic waveforms for tasks including phase detection \cite{laurenti2026audio}, and a multimodal time-series language model has been fine-tuned for event classification, phase picking and magnitude estimation \cite{blanco2026chatting}.

General forecasting models are a plausible basis for phase picking because a phase arrival marks a sharp departure from a seismogram's recent behavior: new energy arrives, and both frequency content and component ratios change. A model trained to forecast diverse series must track how a signal evolves, so its internal representations may encode such departures while depending less on the noise conditions, instruments and source--receiver geometry of a single seismic network.

In this study we introduce TimesFM-Picker, which trains only a small head on the internal representations of TimesFM 3.0 to output P- and S-phase probabilities. Our main reference is PhaseNet trained on the same traces with the recipe of the SeisBench benchmark. We address three questions: whether TimesFM-Picker picks more accurately than this PhaseNet, whether it needs less training data, and whether it transfers better to a dataset it was not trained on. These are the conditions that limit monitoring in practice: weak arrivals that determine catalog completeness, and new networks with few labeled picks. We also compare it with pretrained seismic pickers and with SeisLM, a foundation model pretrained on seismic waveforms.

\section{Data and Methods}\label{sec:2}

\subsection{Data}\label{sec:2.1}

We use STEAD \cite{mousavi2019stead} and INSTANCE \cite{michelini2021instance}, the two large datasets of the SeisBench pick benchmark that contain both P and S picks and noise records (Table~S1). STEAD contains 60~s recordings from stations worldwide, mostly in North America; INSTANCE contains 120~s recordings from Italian networks. Both contain three-component 100~Hz recordings with the fixed splits of the benchmark. Each picker is trained on one dataset and tested on both, giving two in-domain and two cross-domain combinations (STEAD $\rightarrow$ INSTANCE, INSTANCE $\rightarrow$ STEAD). All models use the same random subset of 50,000 training traces per dataset, with noise records in their natural proportion. The INSTANCE splits are event-disjoint, whereas the STEAD splits are not, and some stations appear in both datasets.

\subsection{TimesFM-Picker}\label{sec:2.2}

TimesFM 3.0 \cite{das2024decoder,google2025timesfm} is a decoder-only transformer with about 330 million parameters, pretrained to forecast unseen time series. Its pretraining data \cite{google2025timesfm} comprise the GIFT-Eval pretraining collection \cite{aksu2024gifteval}, Wikimedia pageviews, Google Trends queries and synthetic series, and include no seismic dataset. The model divides a series into patches of 32 samples and processes them with 20 transformer layers of width 1,280, which attend causally along time (each patch only to earlier ones) and across the variates of a multivariate series, here the three components.

As with PhaseNet and EQTransformer, records are not frequency-filtered. Each component has the mean of its first second removed and is divided by the standard deviation of its first 2~s, and the three components enter TimesFM together as a three-variate series. Since this scaling removes their relative amplitudes, the head also receives four energy features per patch (Text S1).

\begin{figure}[!htbp]
\centering
\includegraphics[width=0.9\textwidth]{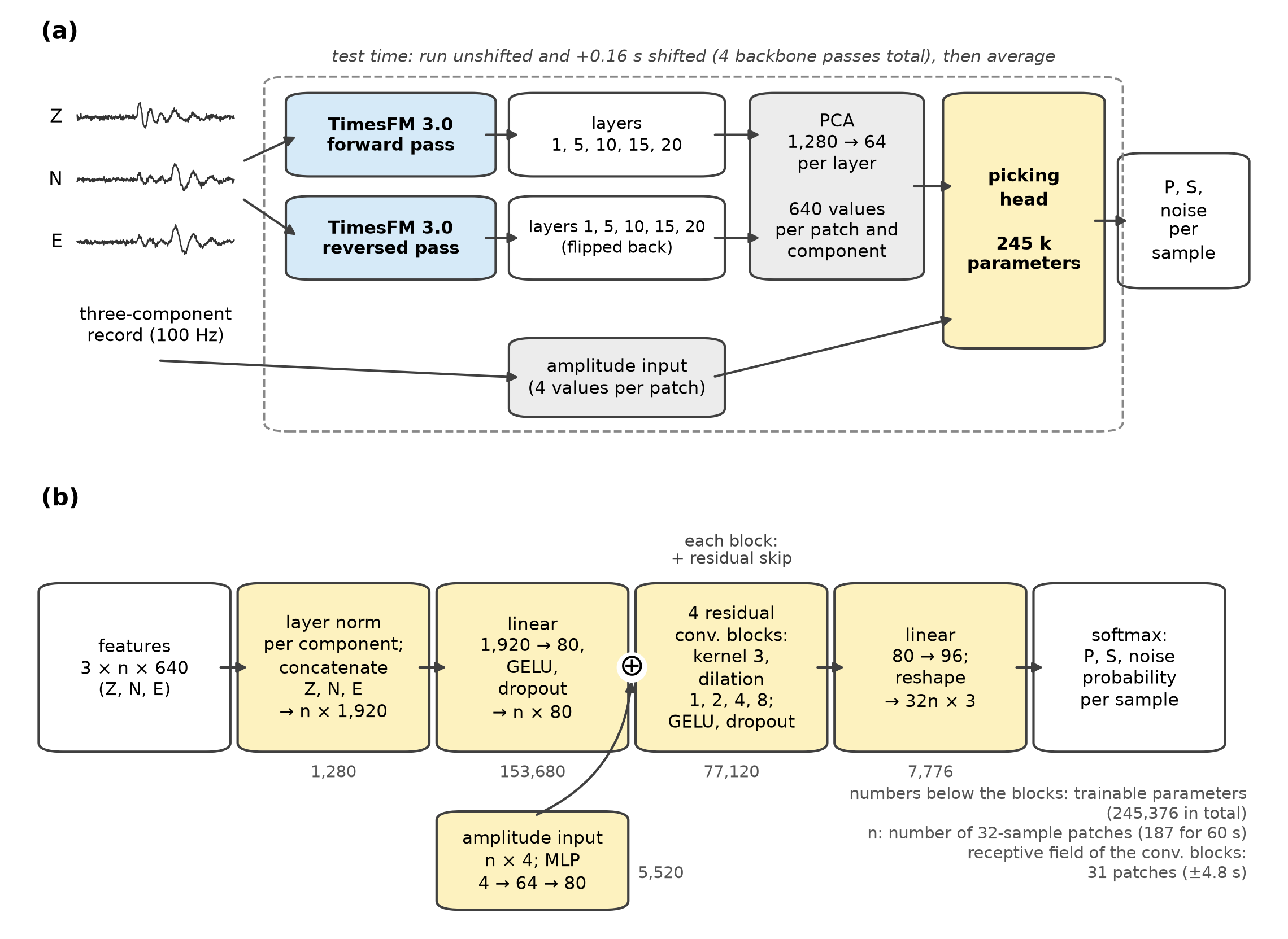}
\caption{TimesFM-Picker. (a) Overview of the frozen forward and time-reversed TimesFM 3.0 passes, multi-layer PCA feature extraction and test-time half-patch averaging (four backbone passes in total); only the picking head is trained. (b) Architecture of the picking head, with tensor shapes ($n$: number of patches) and trainable parameter counts. GELU: Gaussian error linear unit; MLP: multilayer perceptron.}
\label{fig:1}
\end{figure}

TimesFM-Picker reads out layers 1, 5, 10, 15 and 20 from two passes, one over the record and one over its time-reversed copy (Figure~\ref{fig:1}a). Because TimesFM is causal, the forward pass summarizes only the signal before each patch, while the reversed pass supplies the signal that follows it. Reading out early and intermediate layers in addition to the last one preserves local waveform detail as well as longer-range context. Each of the ten representations is reduced to 64 values by a principal component analysis fitted on unlabeled records of the training dataset.

The head maps these patch-level features and amplitude inputs to per-sample P, S and noise probabilities via component-wise normalization, a linear projection to 80 channels, four residual convolution blocks spanning $\pm$4.8~s (longer-range context is already captured by TimesFM) and a linear output layer restoring 10~ms resolution (Figure~\ref{fig:1}b). It has 245,376 trainable parameters, fewer than PhaseNet (268,443) and less than 0.1\% of the size of TimesFM.

\subsection{Training}\label{sec:2.3}

The labels are three probability traces per record, defined as in the SeisBench implementation of PhaseNet: each P or S analyst pick is represented by a Gaussian with a standard deviation of 0.1~s (half the width used for PhaseNet), and the noise trace takes the remaining probability. The head is trained with cross-entropy loss on 60~s windows (randomly shifted STEAD records and random 60~s crops of INSTANCE records), each extracted at three sub-patch offsets (0, 0.11 and 0.21~s) so that arrivals appear across positions within a 32-sample patch. Because TimesFM itself is frozen, its features are computed once and reused in every epoch. We train the head with AdamW and random horizontal-component swapping, holding out 10\% of the training traces for early stopping. At test time, TimesFM-Picker averages the probabilities predicted on the unshifted record and a copy shifted by half a patch (0.16~s).

\subsection{Baselines}\label{sec:2.4}

Our main baseline is PhaseNet retrained from scratch on the same 50,000 traces with the benchmark recipe \cite{munchmeyer2022which} (``retrained PhaseNet''). We also evaluate the SeisBench pretrained PhaseNet and EQTransformer models, which were trained on 16 to 22 times more traces. For PhaseNet, we also fine-tune the pretrained model of each dataset on the 50,000 training traces of the other, with the same recipe and the checkpoint of lowest development loss on the target dataset (``fine-tuned PhaseNet''). Finally, we compare with SeisLM \cite{liu2024seislm}, a seismic foundation model pretrained on unlabeled waveforms of eight SeisBench datasets including the training splits of STEAD and INSTANCE. We fine-tune all 11.3 million parameters of SeisLM-base, using its authors' picking head and training configuration, on the same 50,000 traces and nested subsets (``fine-tuned SeisLM''). For SeisLM, fine-tuning is the training of the picker itself, not a transfer from one dataset to the other.

\subsection{Evaluation}\label{sec:2.5}

We evaluate the picks that each model makes on complete test records. Picks are the peaks of the P and S probability traces that exceed a decision threshold; as in the benchmark, this threshold is chosen for each model and combination to maximize F1 on the development split of the test dataset. Thresholds taken from the training dataset instead correspond to a picker deployed in a new region without labeled data (Text S2).

A pick counts as correct if it lies within 0.5~s (or 0.1~s) of an analyst pick of the same phase, matched one to one; every other pick, whether on an event or a noise record, counts against precision. Picks within 1~s of either end of a record are ignored to avoid edge effects. We report precision, recall, F1, the mean absolute error of correct picks and the false-alarm rate (the share of noise records with at least one pick).

In addition, we score the three tasks of the pick benchmark (event detection, P-versus-S identification and onset time) with its published targets. Finally, to measure data efficiency, we train TimesFM-Picker, the retrained PhaseNet and the fine-tuned SeisLM on nested subsets of 5,000, 10,000 and 25,000 traces, keeping the same maximum number of optimizer steps as for the full set. Further implementation, training and evaluation details are given in Text S1.

\subsection{Use of AI Tools}\label{sec:2.6}

The AI assistants Claude (Anthropic) and Gemini (Google) were used to help write and debug the code for the experiments, analyses and figures, to search the literature and to edit the manuscript text. The authors reviewed all code, results and text and take full responsibility for the content of this article.

\section{Results}\label{sec:3}

\subsection{Picking Performance With the Same Training Data}\label{sec:3.1}

We first compare the pickers trained on the same 50,000 traces. TimesFM-Picker reaches a higher F1 score than the retrained PhaseNet in all eight combinations of dataset and phase at both 0.5~s and 0.1~s tolerance (Table~\ref{tab:2}), with the largest gains on INSTANCE and across datasets. Both precision and recall contribute to these gains, and TimesFM-Picker raises fewer false alarms on noise records in every combination, most clearly for P picks across datasets (Tables~S2 and~S3). The same head trained on the raw waveform or on the features of an untrained TimesFM scores lower in every group at both tolerances (Table~\ref{tab:2}), so the gain depends on the pretrained representations rather than on the head architecture.

\begin{table}[!htbp]
\centering
\small
\caption{F1 score at 0.5~s and 0.1~s tolerance on the test splits for models trained on the same 50,000 traces, averaged over the two in-domain and the two cross-domain combinations. Includes the two control heads (raw waveform and untrained TimesFM features) and the fine-tuned SeisLM (Section~\ref{sec:3.3}). Results for every combination are given in Tables~S2 and~S3.}
\label{tab:2}
\fit{%
\begin{tabular}{llrrrr}
\toprule
Tolerance & Model & In-domain P & In-domain S & Cross-domain P & Cross-domain S \\
\midrule
0.5~s & TimesFM-Picker & \textbf{0.941} & \textbf{0.875} & \textbf{0.887} & \textbf{0.814} \\
 & PhaseNet, retrained & 0.912 & 0.832 & 0.826 & 0.763 \\
 & SeisLM, fine-tuned & 0.923 & 0.849 & 0.879 & 0.784 \\
 & Head on the raw waveform & 0.892 & 0.830 & 0.828 & 0.783 \\
 & Head on untrained TimesFM features & 0.881 & 0.847 & 0.770 & 0.789 \\
\addlinespace[4pt]
0.1~s & TimesFM-Picker & \textbf{0.821} & \textbf{0.679} & \textbf{0.759} & \textbf{0.590} \\
 & PhaseNet, retrained & 0.789 & 0.632 & 0.706 & 0.508 \\
 & SeisLM, fine-tuned & 0.808 & 0.659 & 0.748 & 0.563 \\
 & Head on the raw waveform & 0.767 & 0.634 & 0.699 & 0.535 \\
 & Head on untrained TimesFM features & 0.726 & 0.633 & 0.633 & 0.536 \\
\bottomrule
\end{tabular}}
\end{table}

The advantage across datasets does not depend on the choice of decision threshold: taking thresholds from the training dataset lowers the F1 of TimesFM-Picker by 0.003 for P and 0.03 for S, less than that of the retrained PhaseNet (0.020 and 0.033). The advantage also holds in further checks with other training seeds, station-clustered confidence intervals, overlap-free test subsets and a tuned PhaseNet (Text S2).

\subsection{Less Training Data}\label{sec:3.2}

\begin{figure}[!htbp]
\centering
\includegraphics[width=0.96\textwidth]{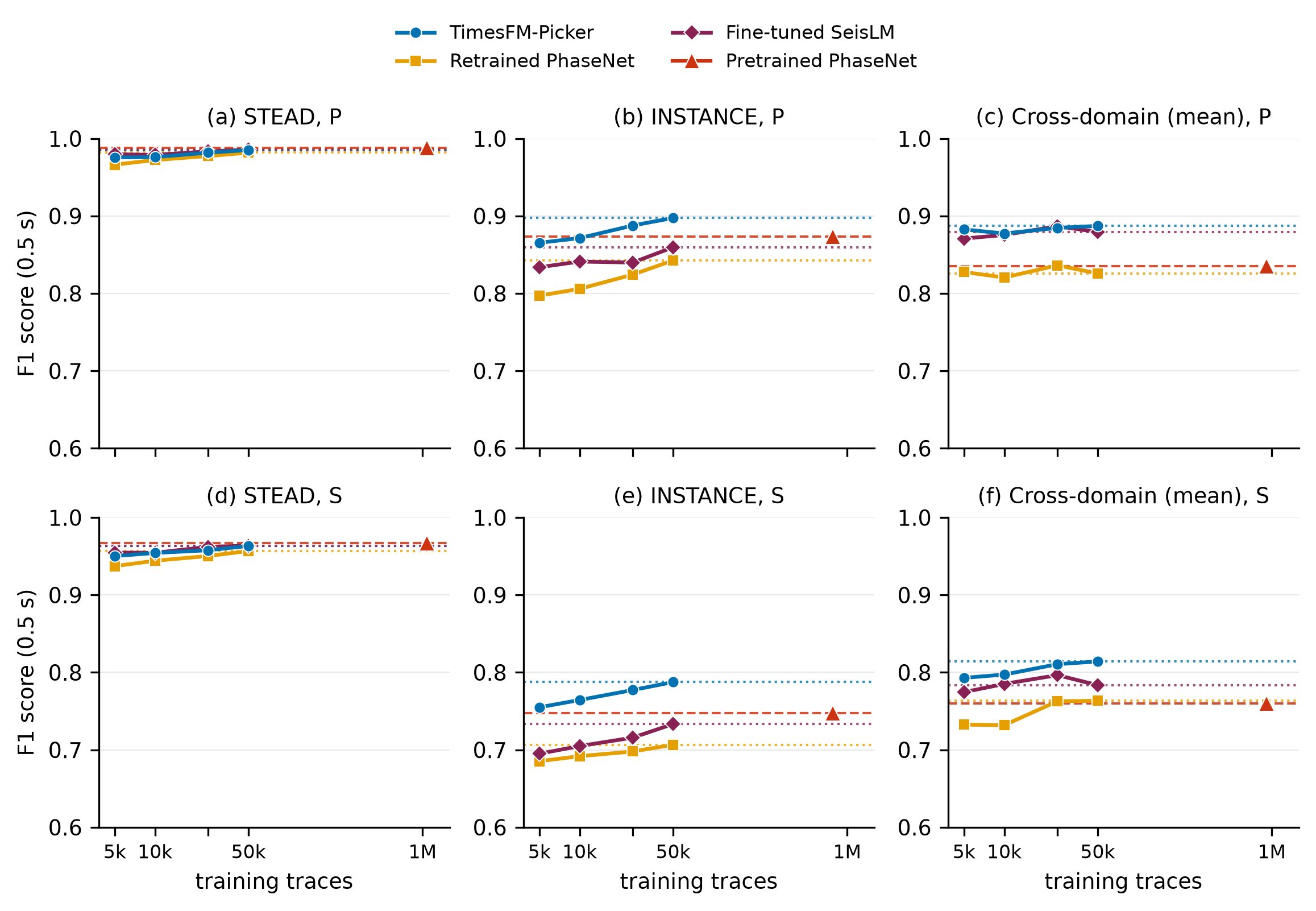}
\caption{F1 score at 0.5~s tolerance against the number of training traces for TimesFM-Picker, PhaseNet and the fine-tuned SeisLM trained on the same nested subsets, in-domain on STEAD and INSTANCE and averaged over the two cross-domain combinations. Dotted lines mark the 50,000-trace levels; triangles and dashed lines mark the pretrained PhaseNet trained on the full splits (Table~S1).}
\label{fig:2}
\end{figure}

We next ask how much training data TimesFM-Picker needs. At 0.5~s tolerance, it requires roughly a tenth of the training data of PhaseNet (Figure~\ref{fig:2}): trained on 5,000 traces, it exceeds PhaseNet trained on 50,000 on INSTANCE and across datasets, and comes within 0.007 of it on STEAD. The same pattern holds at 0.1~s tolerance: with 5,000 traces it matches or exceeds PhaseNet trained on 50,000 on INSTANCE and across datasets, and on STEAD it does so with 10,000 traces for P and 25,000 for S.

With 5,000 to 25,000 traces, TimesFM-Picker also exceeds the pretrained PhaseNet, trained on the full splits, across datasets and for INSTANCE S picks, and with 25,000 traces for INSTANCE P picks, while remaining slightly below it on STEAD (Figure~\ref{fig:2}). The fine-tuned SeisLM (Section~\ref{sec:3.3}), trained on the same subsets, remains below TimesFM-Picker on INSTANCE at every size.

\subsection{Comparison With Other Models}\label{sec:3.3}

\begin{figure}[!htbp]
\centering
\includegraphics[width=\textwidth]{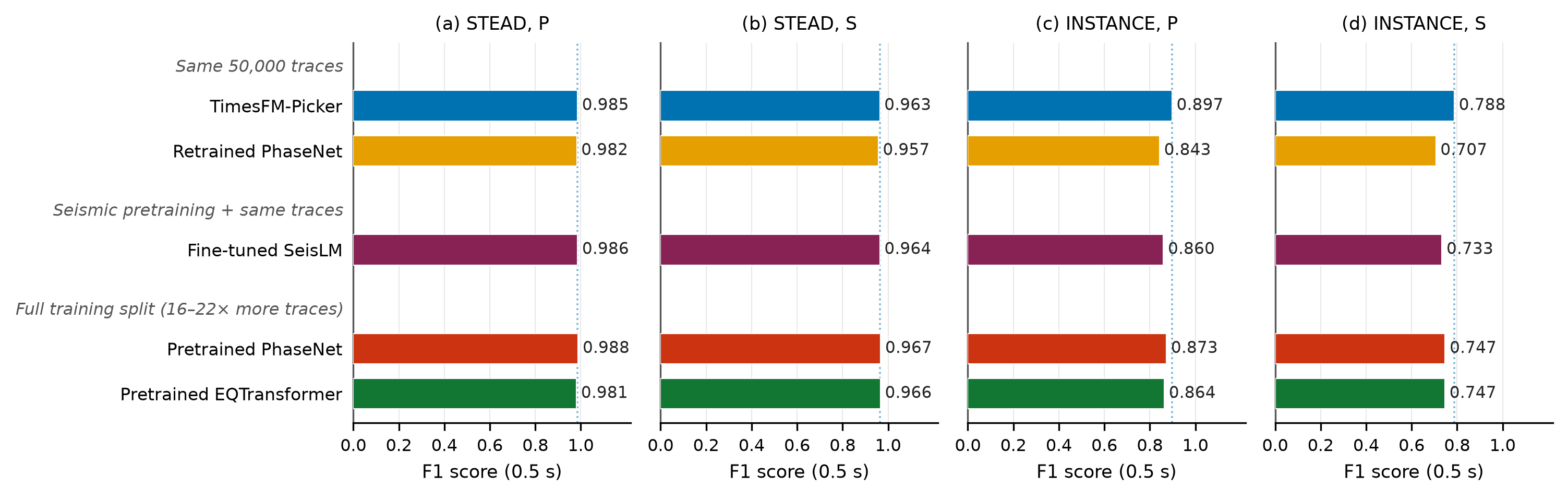}
\caption{F1 score at 0.5~s tolerance within datasets. TimesFM-Picker and the retrained PhaseNet are trained on the same 50,000 traces, the fine-tuned SeisLM on the same traces after its seismic pretraining, and the pretrained PhaseNet and EQTransformer on the full training split. The dotted line marks TimesFM-Picker.}
\label{fig:3}
\end{figure}

Within datasets (Figure~\ref{fig:3}), the retrained PhaseNet and the fine-tuned SeisLM, trained on the same 50,000 traces, are within 0.007 of TimesFM-Picker on STEAD and 0.04--0.08 behind it on INSTANCE. The pretrained PhaseNet and EQTransformer, trained on 16 to 22 times more traces, are up to 0.004 ahead on STEAD but 0.02--0.04 behind on INSTANCE.

\begin{figure}[!htbp]
\centering
\includegraphics[width=\textwidth]{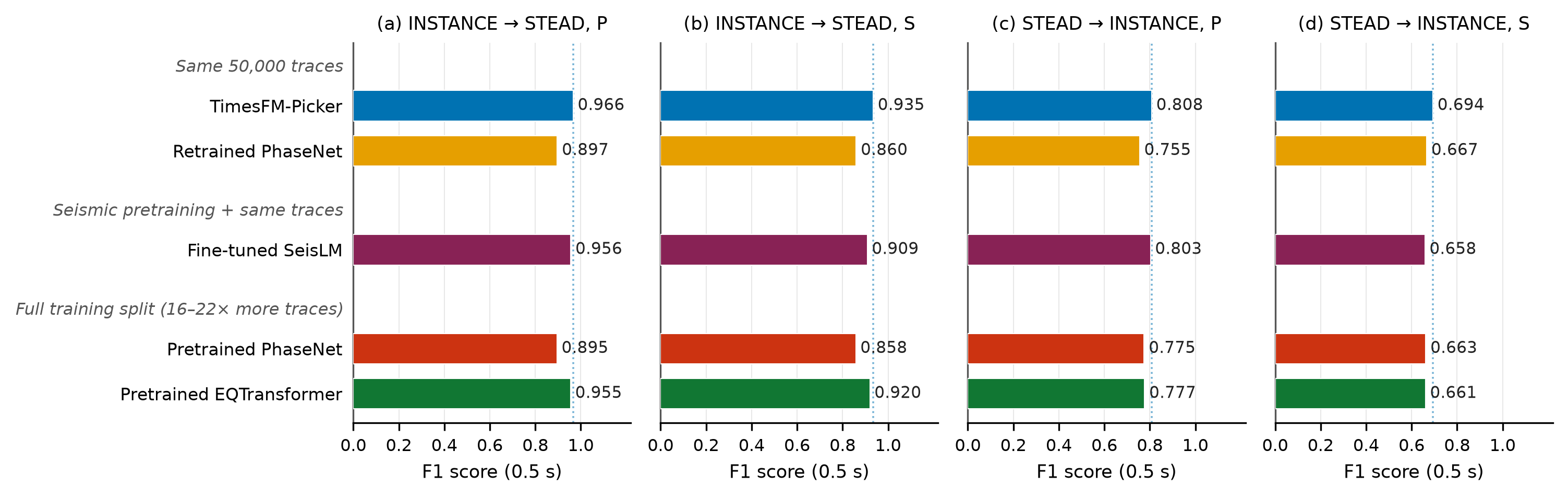}
\caption{F1 score at 0.5~s tolerance across datasets (training $\rightarrow$ test), in the format of Figure~\ref{fig:3}; every model is trained on the other dataset and sees no labels of the test dataset.}
\label{fig:4}
\end{figure}

Across datasets (Figure~\ref{fig:4}), where no model sees labels of the test dataset, TimesFM-Picker scores highest in all four combinations: 0.03--0.08 above the retrained and the pretrained PhaseNet, 0.01--0.03 above the pretrained EQTransformer, and on par with the fine-tuned SeisLM for STEAD $\rightarrow$ INSTANCE P and 0.01--0.04 above it elsewhere. When labels of the new dataset exist, the usual remedy is fine-tuning. Fine-tuning the pretrained PhaseNet of one dataset on the 50,000 traces of the other gives F1 scores within 0.01 of PhaseNet retrained from scratch on those traces, so TimesFM-Picker trained on the same traces stays 0.05--0.07 ahead on INSTANCE and on par on STEAD.

\subsection{Which Arrivals Benefit}\label{sec:3.4}

\begin{figure}[!htbp]
\centering
\includegraphics[width=0.85\textwidth]{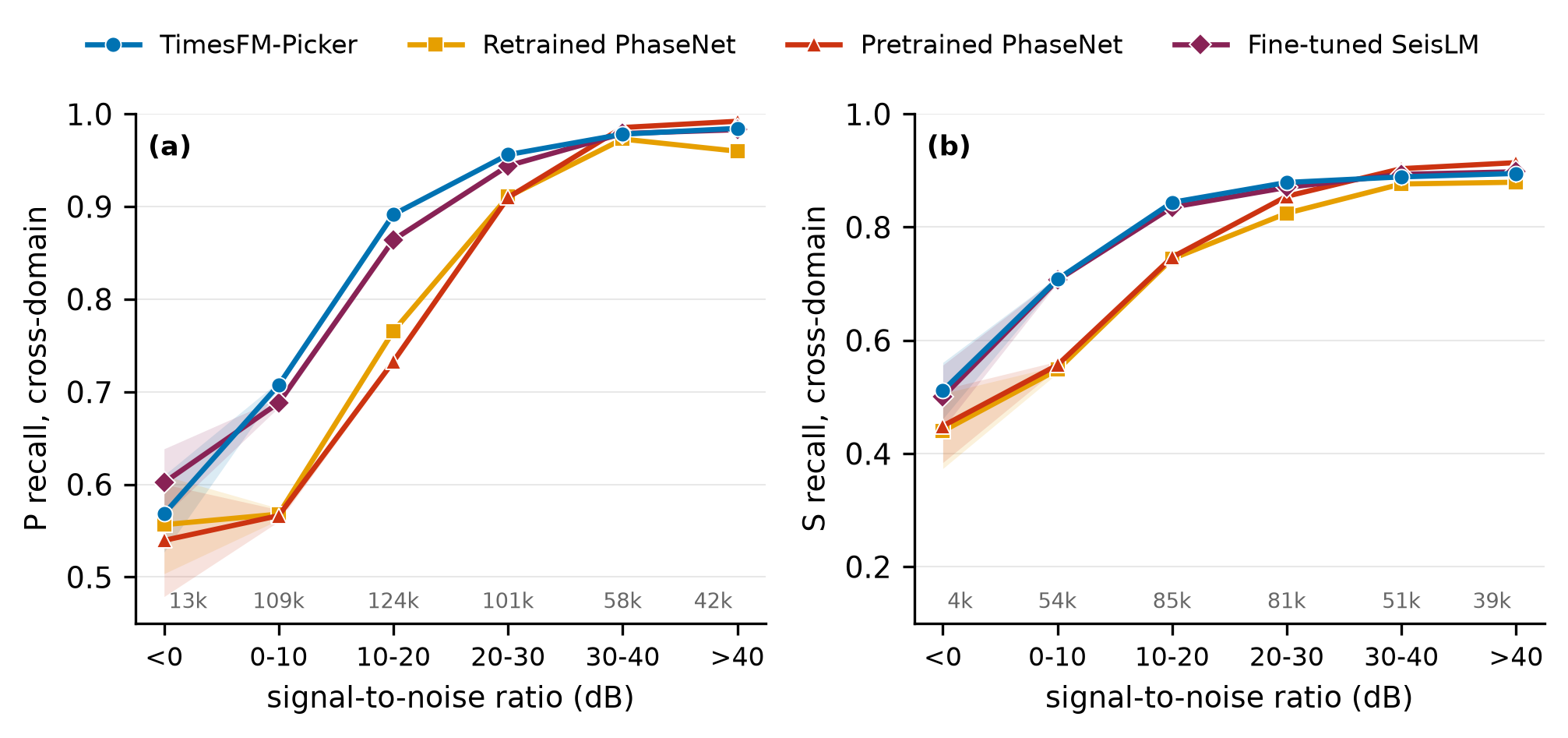}
\caption{Cross-domain recall at 0.5~s tolerance against signal-to-noise ratio (SNR, averaged over the three components) for (a) P and (b) S arrivals, shown as the unweighted mean of the two cross-domain combinations. Records without metadata are excluded. Gray numbers give total arrivals per bin, and bands show 95\% Wilson intervals.}
\label{fig:5}
\end{figure}

To see where the gains arise, we break recall down by signal-to-noise ratio (SNR), epicentral distance and magnitude. Across datasets, the gains over the retrained PhaseNet are largest for arrivals with an SNR of 0--20~dB (Figure~\ref{fig:5}) and persist across magnitudes and epicentral distances (Figure~S1).

Compared with the pretrained PhaseNet, the gains persist up to 30~dB SNR, above which the pretrained model finds slightly more arrivals (Figure~\ref{fig:5}). The fine-tuned SeisLM stays close to TimesFM-Picker, which is ahead in most SNR bins.

\subsection{Pick Timing and Benchmark Tasks}\label{sec:3.5}

A picker must also time the arrivals it detects. TimesFM-Picker times its correct picks at least as accurately as the retrained PhaseNet in seven of the eight combinations (Tables~S2 and~S3). The exception is the P picks of the STEAD-trained model on INSTANCE, whose mean absolute error is slightly larger (71 versus 68~ms); the difference is confined to strong-motion channels, which STEAD does not contain. Pick-time errors and false-alarm rates are similar to those of the fine-tuned SeisLM.

The benchmark tasks lead to the same conclusion. TimesFM-Picker outperforms the retrained PhaseNet in event detection, P/S identification and S onset accuracy both within and across datasets, and in P onset accuracy across datasets while matching it within datasets (Table~\ref{tab:3}). Results for every combination, including the pretrained models and the fine-tuned SeisLM, are given in Table~S4.

\begin{table}[!htbp]
\centering
\small
\caption{Benchmark tasks on the test splits for the models trained on the same 50,000 traces, averaged over the in-domain and the cross-domain combinations. AUC: area under the receiver operating characteristic curve (event detection); MCC: Matthews correlation coefficient (P-versus-S identification); MAE: mean absolute onset error.}
\label{tab:3}
\fit{%
\begin{tabular}{llrrrr}
\toprule
Model & Domain & Detection AUC & P/S MCC & P MAE (s) & S MAE (s) \\
\midrule
TimesFM-Picker & in-domain & \textbf{0.990} & \textbf{0.987} & \textbf{0.166} & \textbf{0.156} \\
PhaseNet, retrained & in-domain & 0.985 & 0.981 & \textbf{0.166} & 0.177 \\
\addlinespace[3pt]
TimesFM-Picker & cross-domain & \textbf{0.980} & \textbf{0.972} & \textbf{0.233} & \textbf{0.207} \\
PhaseNet, retrained & cross-domain & 0.955 & 0.936 & 0.408 & 0.256 \\
\bottomrule
\end{tabular}}
\end{table}

\subsection{Computational Cost}\label{sec:3.6}

The gains come at a computational cost. Because inference runs four passes of a 330-million-parameter backbone per record, TimesFM-Picker processes data at 242 times real time on one NVIDIA L4 GPU, more than three orders of magnitude slower than PhaseNet and about 26 times slower than the fine-tuned SeisLM. One such GPU can still process about 240 three-component stations in real time, so the cost matters most for reprocessing long archives. Training is cheap by comparison: features for the 50,000 training records at three sub-patch offsets are extracted once in about 5.2 hours on the same GPU, after which the head trains in roughly 0.8--1.3 hours.

\section{Discussion and Conclusions}\label{sec:4}

\subsection{Why a General-Purpose Forecasting Model Helps to Pick Phases}\label{sec:4.1}

Two properties help explain why TimesFM-Picker performs well, especially across datasets. The first is the breadth of its pretraining. Because TimesFM was pretrained on diverse real and synthetic series from many domains, its representations are not specialized to the noise, instruments or source--receiver geometry of any seismic network. Keeping the backbone frozen and training only a compact head ($<0.1\%$ of the model) then guards against overfitting to the training network. This agrees with the gains being largest across datasets and for low-SNR arrivals (Sections~\ref{sec:3.1} and~\ref{sec:3.4}). The two controls (Table~\ref{tab:2}) show that the gains come from the pretrained representations rather than from the architecture. These representations are not specific to TimesFM: with a head of the same design on one pass of a second time-series foundation model, Chronos-2 \cite{ansari2025chronos2}, the picker matches the retrained PhaseNet on the development splits (mean F1 of 0.838 versus 0.835 at 0.5~s), though it stays below a TimesFM head of the same size (0.850). The second, more tentative, is the forecasting objective: to forecast a series, a model must track how the signal departs from its recent past, and a phase arrival is such a departure.

Although TimesFM operates on 32-sample (0.32~s) patches, TimesFM-Picker outperforms PhaseNet at 0.1~s tolerance (Table~\ref{tab:2}): the multi-layer read-outs, the two passes, sub-patch shift training and half-patch averaging together recover onset precision below the patch length. Even so, the limits of patch compression and unseen instruments remain visible in timing errors: within STEAD, the pretrained PhaseNet retains sharper P picks (0.1~s F1 of 0.941 versus 0.906), and P timing degrades on unseen strong-motion channels (Section~\ref{sec:3.5}).

\subsection{Implications for Seismology and Seismic Foundation Models}\label{sec:4.2}

Current seismic foundation models are pretrained from scratch on curated waveform archives \cite{liu2024seislm,li2024seist,si2024seisclip,sheng2025seismic,saad2026utrans}. That a model pretrained without seismic data matches or exceeds a fine-tuned seismic foundation model suggests that seismic waveforms share enough temporal structure with general time series for broad pretraining to transfer usefully. Future seismic foundation models therefore need not rely on seismic data and objectives alone. Two directions follow: initializing from a general time-series foundation model and continuing the pretraining on seismic archives, as has been done with an audio-compression model \cite{laurenti2026audio}, and comparing causal forecasting with masked-reconstruction objectives under matched conditions.

The gains at low SNR and with little training data matter most where labeled data are scarce, as in newly deployed regional networks or induced-seismicity monitoring, and picking more weak arrivals may improve catalog completeness after phase association. Because the backbone is frozen and each task requires only a compact head ($\approx$1~MB) on the same precomputed features, these representations could also support seismic tasks with far fewer labels than phase picking, including first-motion polarity, event classification and magnitude estimation. Finally, although TimesFM-Picker is far slower than PhaseNet (Section~\ref{sec:3.6}), its low-data accuracy and robustness across datasets make it a candidate teacher model: in a sparsely labeled region, it could supply pseudo-labels or soft targets for training a compact, fast picker of the size of PhaseNet. General time-series foundation models therefore merit further study in seismology, as backbones in their own right and as a starting point for the pretraining of seismic foundation models.

\subsection{Limitations and Open Questions}\label{sec:4.3}

Our comparison with SeisLM cannot separate the effect of general-purpose pretraining from differences in model scale, pretraining volume and training objective. TimesFM 3.0 has roughly 30 times as many parameters as SeisLM-base (330 million versus 11.3 million), was pretrained on far more time series and uses causal forecasting rather than masked modeling. Isolating the factor behind the transfer advantage will require controlled experiments with matched model sizes and objectives.

Our evaluation rests on two datasets of local and regional 100~Hz recordings. Teleseismic arrivals, volcanic tremor and ocean-bottom seismograms remain to be tested, as do other sampling rates (such as 20--50~Hz or 200~Hz and above), at which a fixed 32-sample patch spans a different duration. On INSTANCE, TimesFM-Picker processes complete 120~s records, whereas PhaseNet and the fine-tuned SeisLM use 30~s sliding windows; the advantage persists on the 60~s windows of the benchmark (Table~\ref{tab:3}; Table~S4). Finally, we evaluated segmented records: on continuous streams, windows need not begin in pre-event noise, and the reversed pass requires waiting until the end of each window before finalizing picks.

%% file: sections/endmatter.tex
\section*{Open Research}

The STEAD \cite{mousavi2019stead} and INSTANCE \cite{michelini2021instance} datasets, the SeisBench pick benchmark targets \cite{munchmeyer2022which} and the pretrained PhaseNet and EQTransformer weights are publicly available through SeisBench \cite{woollam2022seisbench}. The TimesFM 3.0 weights (\url{https://huggingface.co/google/timesfm-3.0-pytorch}, revision \texttt{43046b85ec22}) and the pretrained SeisLM-base checkpoint (\url{https://huggingface.co/ltlltl2006/seislm-base}, revision \texttt{a9e9f79af940}) are publicly available on Hugging Face. The experiments used PyTorch 2.9.1 \cite{paszke2019pytorch}, SeisBench 0.12.6 \cite{woollam2022seisbench} and the \texttt{timesfm} Python package 3.0.2 \cite{google2025timesfm}. The code, the trained model (heads and PCA matrices) and the score files behind every number of this article are available at \url{https://github.com/traceobservatory/timesfm-picker} and archived on Zenodo \cite{car2026timesfmpicker}.

\section*{Conflict of Interest Disclosure}

The authors declare no conflicts of interest. The computing resources for this study were provided by TRACE, which is supported by Google.org; Google and Google.org had no role in the design of the study, the analysis and interpretation of the results or the decision to publish.

\acknowledgments
This work was carried out with the computing resources of TRACE (Türkiye Real-time AI Catalog for Earthquake
Monitoring and Early Warning; \url{https://trace.bogazici.edu.tr}), a research project and artificial intelligence laboratory for seismology at the Kandilli
Observatory and Earthquake Research Institute, Boğaziçi University, supported by Google.org. We thank
the TimesFM team at Google Research for releasing TimesFM 3.0 openly, and the creators of
the STEAD and INSTANCE datasets and the developers of SeisBench for making their data and software
openly available.

%% file: sections/si_text.tex
\noindent\textbf{Contents of this file}
\begin{enumerate}
\item Texts S1 and S2
\item Figure S1
\item Tables S1 to S4
\end{enumerate}

\noindent\textbf{Introduction}

This Supporting Information gives the implementation, training and evaluation details (Text S1) and the robustness checks (Text S2). Unless stated otherwise, results refer to the test splits, picks within 1~s of the record ends are ignored (Section 2.5), and pick errors are mean absolute errors in milliseconds.

\noindent\textbf{Text S1. Method, Training and Evaluation Details}

\textbf{Input, features and head.} Each record is trimmed at its start to whole 32-sample patches (187 patches for 60~s). Before scaling, four amplitude features are computed per patch: the $\log_{10}$ mean energy of each component relative to the loudest patch across all components of the record and the $\log_{10}$ ratio of vertical to mean horizontal energy. TimesFM 3.0 \cite{google2025timesfm} runs in bfloat16 precision on the whole record; internal normalization uses preceding patches only, keeping the forward pass causal. Each of the ten 1,280-dimensional representations (layers 1, 5, 10, 15 and 20 of both passes) is projected onto its first 64 principal components, fitted per training dataset on 300 unlabeled training records outside the validation set.

\textbf{Training and controls.} Because STEAD P onsets fall on whole seconds, each STEAD training record starts at a random sample leaving at least 2~s before its first arrival (noise records: within the first 10~s) and is zero-padded to 60~s; INSTANCE records (120~s) are cropped to 60~s with the first arrival between 5 and 55~s. Ten percent of the training traces are held out for early stopping (at most 3,000 of them are used) and are not given sub-patch offsets. The head trains with AdamW (initial learning rate $5 \times 10^{-4}$, 0.5-epoch warm-up, cosine decay, weight decay $3 \times 10^{-2}$), dropout 0.15, random N/E swapping and batch size 32, stopping after 4 epochs without validation improvement (maximum 14 epochs; random seed 0). The retrained PhaseNet uses the benchmark recipe \cite{munchmeyer2022which}; 218 of the 50,000 INSTANCE names are absent from SeisBench's training split, leaving 49,782 traces for PhaseNet. The two control heads in Table~1 are trained and evaluated like TimesFM-Picker: the raw-waveform head reads 32-sample waveform patches directly (98,240 parameters), and the untrained-TimesFM control reads the ten layers of a randomly initialized TimesFM (seed 0).

\textbf{Model selection.} All architectural, feature and training choices were selected on the development splits. Earlier comparisons on the test splits motivated the work on onset precision, but every ablation and model selection used the development splits, and the final configuration was evaluated once on the test splits.

\textbf{Fine-tuned SeisLM.} SeisLM-base \cite{liu2024seislm} is fine-tuned with its authors' picking head and STEAD configuration, applied identically to INSTANCE. All 11.3 million parameters are fine-tuned on the same 50,000 traces and nested subsets, and test records are predicted with overlapping 30~s windows.

\textbf{Evaluation.} PhaseNet and EQTransformer use SeisBench's overlapping-window annotation with edge blinding disabled at record ends. Peaks exceeding the threshold (selected on the target development split in steps of 0.05) and separated by at least 0.5~s are matched one to one to analyst picks (same-phase picks within 0.5~s merged) via optimal Hungarian assignment; picks and onsets in zero-padded segments or within 1~s of record ends are ignored. Because records can contain unlabeled arrivals, reported precision is a lower bound. For the benchmark tasks (our scorer reproduces the published in-domain EQTransformer results to within 0.01), PhaseNet and EQTransformer receive their native 30~s and 60~s windows and TimesFM-Picker receives 60~s. The confidence intervals of Tables~\ref{tab:S1} and~\ref{tab:S2} use 1,000 paired bootstrap resamples over test records.

\noindent\textbf{Text S2. Robustness Checks}

\textbf{Random seeds.} Two additional training runs (seeds 1 and 2) vary domain-averaged 0.5~s F1 by up to 0.002 within datasets and 0.030 across them (0.857--0.887 P, 0.808--0.814 S); every run of TimesFM-Picker stays ahead of every run of the retrained PhaseNet (0.826--0.847 P, 0.763--0.774 S cross-domain).

\textbf{Clustered bootstrap.} Resampling events leaves the 95\% F1-difference intervals of Tables~\ref{tab:S1} and~\ref{tab:S2} nearly unchanged. Resampling stations widens them (widest on INSTANCE $\rightarrow$ STEAD: +0.052 to +0.085 P, +0.056 to +0.094 S), and all eight intervals still exclude zero.

\textbf{Dataset overlap.} INSTANCE splits are event-disjoint, whereas 75\% of STEAD test event records share an event with the STEAD training split, and 177 stations appear in both datasets (38\% of INSTANCE and 0.5\% of STEAD test event records). Restricting threshold selection and scoring to records without overlap changes the F1 lead of TimesFM-Picker over PhaseNet by at most 0.005, and all station-clustered 95\% intervals remain above zero.

\textbf{Thresholds and PhaseNet tuning.} Taking decision thresholds from the training dataset's development split drops TimesFM-Picker's cross-domain 0.5~s F1 from 0.887 to 0.884 (P) and from 0.814 to 0.785 (S), keeping it ahead of every baseline whose thresholds are taken in the same way. Selecting PhaseNet's label width and batch size on the development splits raises its mean F1 by 0.011, and TimesFM-Picker still leads in all eight combinations by +0.004 to +0.070 (all 95\% intervals exclude zero).

%% file: sections/si_floats.tex
\begin{table}[!htbp]
\centering
\small
\caption{Datasets and test sets used in this study.}
\label{tab:Sdata}
\fit{%
\begin{tabular}{lllr}
\toprule
Dataset & Records (train / dev / test) & Test analyst picks (P / S) & Test noise records \\
\midrule
STEAD & 1,075,808 / 63,283 / 126,566 & 103,037 / 103,040 & 23,526 \\
INSTANCE & 779,265 / 128,277 / 383,994 & 344,242 / 211,663 & 39,752 \\
\bottomrule
\end{tabular}}
\end{table}

\begin{table}[!htbp]
\centering
\small
\caption{Pick-based evaluation of the P picks of TimesFM-Picker, the retrained PhaseNet and the fine-tuned SeisLM, all trained on the same 50,000 traces, for every combination of training and test dataset (thresholds chosen on the development split of the test dataset). Metrics are at 0.5~s tolerance except F1 (0.1~s). $\Delta$F1: F1 (0.5~s) of TimesFM-Picker minus the retrained PhaseNet; the 95\% paired bootstrap intervals over test records (1,000 resamples) lie within 0.002 of each difference. Error: mean absolute pick-time error of correct picks; FA: share of noise records with at least one pick.}
\label{tab:S1}
\fit{%
\begin{tabular}{llrrrrrrr}
\toprule
Combination & Model & Prec. & Rec. & F1 (0.5~s) & F1 (0.1~s) & Error (ms) & FA (\%) & $\Delta$F1 \\
\midrule
STEAD $\rightarrow$ STEAD & TimesFM-Picker & 0.986 & \textbf{0.985} & 0.985 & \textbf{0.906} & 39 & \textbf{0.4} & +0.003 \\
 & PhaseNet, retrained & \textbf{0.987} & 0.977 & 0.982 & 0.893 & 41 & 0.5 &  \\
 & SeisLM, fine-tuned & 0.986 & \textbf{0.985} & \textbf{0.986} & 0.903 & \textbf{38} & \textbf{0.4} &  \\
\addlinespace[2.5pt]
INSTANCE $\rightarrow$ INSTANCE & TimesFM-Picker & \textbf{0.921} & \textbf{0.875} & \textbf{0.897} & \textbf{0.735} & 68 & 3.2 & +0.055 \\
 & PhaseNet, retrained & 0.853 & 0.833 & 0.843 & 0.686 & 69 & 3.7 &  \\
 & SeisLM, fine-tuned & 0.871 & 0.848 & 0.860 & 0.714 & \textbf{63} & \textbf{2.8} &  \\
\addlinespace[2.5pt]
INSTANCE $\rightarrow$ STEAD & TimesFM-Picker & 0.970 & \textbf{0.963} & \textbf{0.966} & \textbf{0.871} & \textbf{45} & 3.5 & +0.069 \\
 & PhaseNet, retrained & 0.947 & 0.852 & 0.897 & 0.794 & 48 & 5.1 &  \\
 & SeisLM, fine-tuned & \textbf{0.973} & 0.940 & 0.956 & 0.844 & 48 & \textbf{2.3} &  \\
\addlinespace[2.5pt]
STEAD $\rightarrow$ INSTANCE & TimesFM-Picker & \textbf{0.859} & 0.763 & \textbf{0.808} & 0.647 & 71 & 2.8 & +0.053 \\
 & PhaseNet, retrained & 0.761 & 0.750 & 0.755 & 0.617 & 68 & 10.3 &  \\
 & SeisLM, fine-tuned & 0.837 & \textbf{0.771} & 0.803 & \textbf{0.652} & \textbf{65} & \textbf{2.7} &  \\
\bottomrule
\end{tabular}}
\end{table}

\begin{table}[!htbp]
\centering
\small
\caption{Pick-based evaluation of the S picks, as in Table~\ref{tab:S1}.}
\label{tab:S2}
\fit{%
\begin{tabular}{llrrrrrrr}
\toprule
Combination & Model & Prec. & Rec. & F1 (0.5~s) & F1 (0.1~s) & Error (ms) & FA (\%) & $\Delta$F1 \\
\midrule
STEAD $\rightarrow$ STEAD & TimesFM-Picker & \textbf{0.966} & \textbf{0.961} & 0.963 & \textbf{0.791} & 65 & \textbf{0.5} & +0.007 \\
 & PhaseNet, retrained & \textbf{0.966} & 0.948 & 0.957 & 0.771 & 68 & 1.4 &  \\
 & SeisLM, fine-tuned & \textbf{0.966} & \textbf{0.961} & \textbf{0.964} & 0.787 & \textbf{64} & 0.8 &  \\
\addlinespace[2.5pt]
INSTANCE $\rightarrow$ INSTANCE & TimesFM-Picker & \textbf{0.783} & \textbf{0.792} & \textbf{0.788} & \textbf{0.566} & 89 & \textbf{2.2} & +0.081 \\
 & PhaseNet, retrained & 0.675 & 0.741 & 0.707 & 0.493 & 94 & 2.9 &  \\
 & SeisLM, fine-tuned & 0.716 & 0.752 & 0.733 & 0.531 & \textbf{87} & \textbf{2.2} &  \\
\addlinespace[2.5pt]
INSTANCE $\rightarrow$ STEAD & TimesFM-Picker & \textbf{0.958} & \textbf{0.913} & \textbf{0.935} & \textbf{0.702} & \textbf{81} & 1.8 & +0.075 \\
 & PhaseNet, retrained & 0.922 & 0.806 & 0.860 & 0.589 & 92 & 2.6 &  \\
 & SeisLM, fine-tuned & 0.938 & 0.881 & 0.909 & 0.678 & \textbf{81} & \textbf{1.6} &  \\
\addlinespace[2.5pt]
STEAD $\rightarrow$ INSTANCE & TimesFM-Picker & \textbf{0.648} & 0.747 & \textbf{0.694} & \textbf{0.477} & \textbf{99} & \textbf{2.0} & +0.027 \\
 & PhaseNet, retrained & 0.621 & 0.720 & 0.667 & 0.426 & 111 & 2.4 &  \\
 & SeisLM, fine-tuned & 0.574 & \textbf{0.773} & 0.658 & 0.448 & 102 & 3.1 &  \\
\bottomrule
\end{tabular}}
\end{table}

\begin{table}[!htbp]
\centering
\small
\caption{Benchmark tasks on the test splits for every combination of training and test dataset. AUC: detection; MCC: P/S identification; MAE: mean absolute onset error.}
\label{tab:S3}
\fit{%
\begin{tabular}{llrrrr}
\toprule
Combination & Model & Detection AUC & P/S MCC & P MAE (s) & S MAE (s) \\
\midrule
STEAD $\rightarrow$ STEAD & TimesFM-Picker & \textbf{1.000} & \textbf{0.998} & 0.067 & 0.100 \\
 & PhaseNet, retrained & 0.999 & 0.996 & 0.077 & 0.107 \\
 & PhaseNet, pretrained & \textbf{1.000} & 0.997 & \textbf{0.054} & \textbf{0.092} \\
 & EQTransformer, pretrained & \textbf{1.000} & \textbf{0.998} & 0.066 & 0.102 \\
 & SeisLM, fine-tuned & \textbf{1.000} & \textbf{0.998} & 0.067 & 0.099 \\
\addlinespace[3pt]
INSTANCE $\rightarrow$ INSTANCE & TimesFM-Picker & \textbf{0.980} & \textbf{0.976} & 0.264 & 0.213 \\
 & PhaseNet, retrained & 0.971 & 0.966 & 0.255 & 0.247 \\
 & PhaseNet, pretrained & 0.979 & 0.972 & \textbf{0.198} & \textbf{0.211} \\
 & EQTransformer, pretrained & 0.957 & 0.970 & 0.227 & 0.229 \\
 & SeisLM, fine-tuned & 0.976 & 0.968 & 0.248 & 0.229 \\
\addlinespace[3pt]
INSTANCE $\rightarrow$ STEAD & TimesFM-Picker & \textbf{0.999} & \textbf{0.997} & \textbf{0.084} & \textbf{0.130} \\
 & PhaseNet, retrained & 0.993 & 0.962 & 0.286 & 0.172 \\
 & PhaseNet, pretrained & 0.994 & 0.970 & 0.605 & 0.154 \\
 & EQTransformer, pretrained & 0.990 & 0.990 & 0.189 & 0.139 \\
 & SeisLM, fine-tuned & 0.998 & 0.995 & 0.163 & 0.134 \\
\addlinespace[3pt]
STEAD $\rightarrow$ INSTANCE & TimesFM-Picker & 0.960 & 0.947 & 0.382 & \textbf{0.283} \\
 & PhaseNet, retrained & 0.916 & 0.910 & 0.530 & 0.340 \\
 & PhaseNet, pretrained & 0.937 & 0.894 & 0.592 & 0.291 \\
 & EQTransformer, pretrained & \textbf{0.964} & \textbf{0.953} & \textbf{0.353} & 0.288 \\
 & SeisLM, fine-tuned & 0.936 & 0.949 & 0.384 & 0.307 \\
\bottomrule
\end{tabular}}
\end{table}

\begin{figure}[!htbp]
\centering
\includegraphics[width=0.92\textwidth]{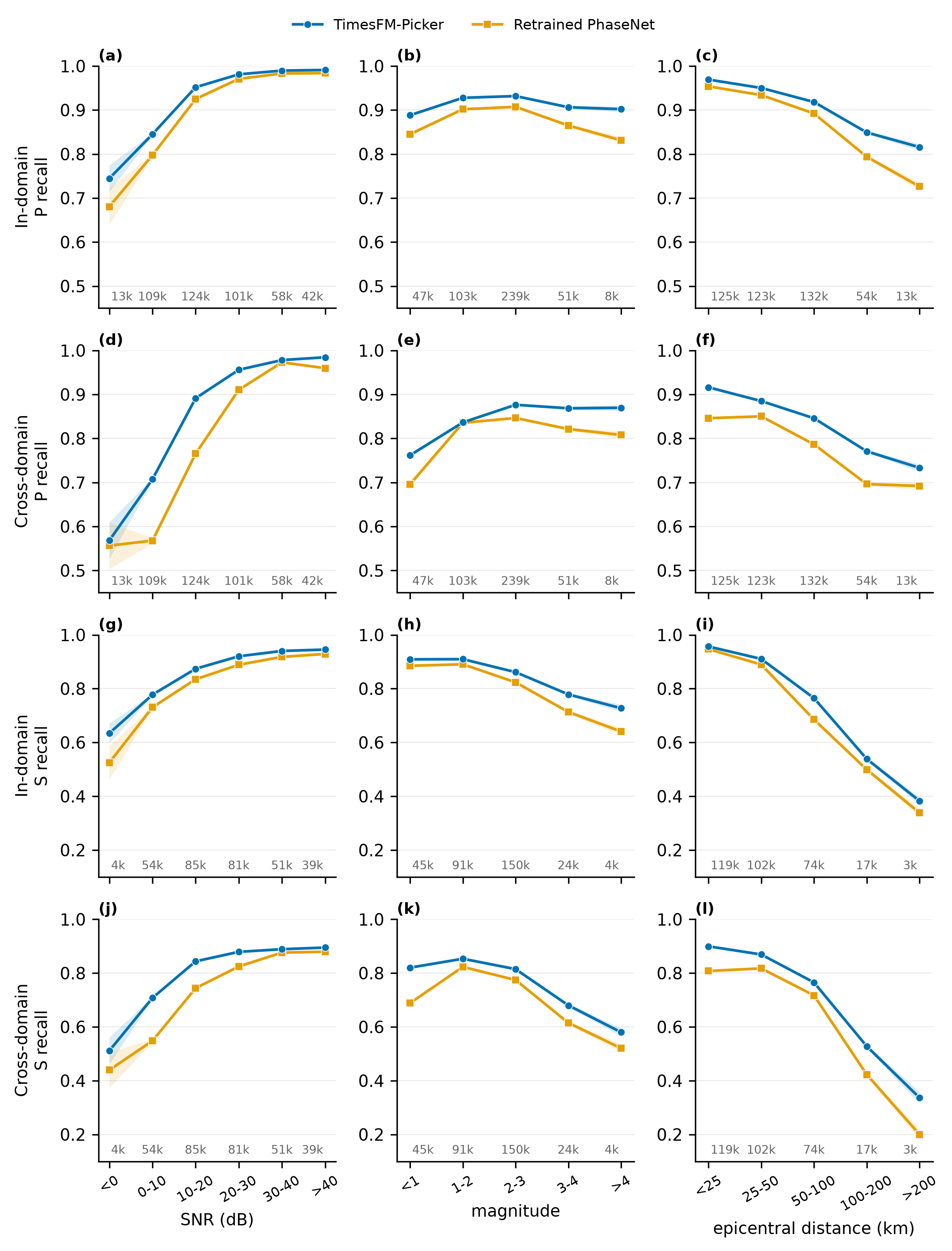}
\caption{Recall of P and S arrivals at 0.5~s tolerance against signal-to-noise ratio (SNR), magnitude (mixed magnitude types from dataset metadata) and epicentral distance for TimesFM-Picker and the retrained PhaseNet, in-domain and cross-domain, each averaged over the two combinations of its kind. SNR, gray numbers and bands as in Figure~5.}
\label{fig:S1}
\end{figure}